\documentclass[10pt,english]{article}
\usepackage{fontspec}
\usepackage{unicode-math}
\usepackage{amsmath}
\usepackage{microtype}
\usepackage{xcolor}
\usepackage{xurl}
\usepackage[numbers,sort&compress]{natbib}
\usepackage{hyperref}
\usepackage[a4paper,margin=0.82in,top=0.88in,bottom=0.85in]{geometry}
\usepackage{longtable,booktabs,array,multirow,calc,tabularx}
\usepackage{placeins}
\usepackage{graphicx}
\usepackage{etoolbox}
\usepackage{caption}
\usepackage{enumitem}
\usepackage{fancyhdr}
\usepackage[main=english]{babel}

\definecolor{MinaraPurple}{HTML}{6D5CE7}
\definecolor{MinaraTint}{HTML}{F0EDFA}
\setlist[itemize]{leftmargin=1.5em,itemsep=2pt,topsep=3pt}
\graphicspath{{ra-figures/}}

\hypersetup{
  pdftitle={Minara Agent: A Finance-Native Runtime with Outcome-Gated Self-Improvement},
  pdfauthor={Enhao Huang, Yinghao Tang, Shuxun Wang, Pengyu Sun, Ling Cheng, Ao Wang, Chunshu Xia, Qionghong Liu, Feida Zhu, Yiming Li, Lowes Yang},
  pdflang={en},
  colorlinks=true,
  linkcolor=MinaraPurple,
  urlcolor=MinaraPurple,
  citecolor=MinaraPurple}

\makeatletter
\patchcmd\longtable{\par}{\if@noskipsec\mbox{}\fi\par}{}{}

\makeatother
\AtBeginEnvironment{longtable}{\small}

\makeatletter
\def\maxwidth{\ifdim\Gin@nat@width>\linewidth\linewidth\else\Gin@nat@width\fi}
\def\maxheight{\ifdim\Gin@nat@height>\textheight\textheight\else\Gin@nat@height\fi}
\makeatother
\setkeys{Gin}{width=\maxwidth,height=\maxheight,keepaspectratio}
\makeatletter
\def\fps@figure{htbp}
\makeatother

\newcommand{\paperauthorlist}{Enhao Huang\(^{1}\)\quad Yinghao Tang\(^{1}\)\quad Shuxun Wang\(^{1}\)\\[2pt]
Pengyu Sun\(^{1}\)\quad Ling Cheng\(^{2}\)\quad Ao Wang\(^{3}\)\\[2pt]
Chunshu Xia\(^{1}\)\quad Qionghong Liu\(^{1}\)\\[2pt]
Feida Zhu\(^{4}\)\quad Yiming Li\(^{5}\)\quad Lowes Yang\(^{6,*}\)}
\newcommand{\paperaffiliations}{\(^{1}\)Zhejiang University\\[1pt]
\(^{2}\)Imperial Global Singapore, Imperial College London\\[1pt]
\(^{3}\)The Hong Kong University of Science and Technology (Guangzhou)\\[1pt]
\(^{4}\)Singapore Management University\\[1pt]
\(^{5}\)Nanyang Technological University\\[1pt]
\(^{6}\)Minara.AI}

\begin{document}
\begin{center}
  \includegraphics[width=0.68in]{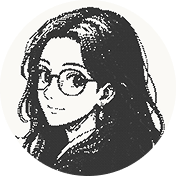}\\[0.55em]
  {\sffamily\bfseries\fontsize{22}{26}\selectfont Minara Agent: A Finance-Native Runtime with\\ Outcome-Gated Self-Improvement}\par
  \vspace{0.7em}
  {\sffamily\large Technical Report}\par
  \vspace{0.5em}
  {\small\href{https://agent.minara.ai}{agent.minara.ai}
  \quad\textperiodcentered\quad \href{https://github.com/Minara-AI/minara-agent}{github.com/Minara-AI/minara-agent}\par}
  {\footnotesize The full contributor list appears at the end of this report.\par}
  \vspace{0.35em}
  {\small September 2026}\par
\end{center}
\vspace{0.4em}
\hrule
\vspace{0.7em}

\begin{abstract}
Financial agents connect research, artifact production, and execution across sessions. These workflows require coherent authorization, persistent context, and feedback from outcomes that emerge after a decision. We present Minara Agent, a finance-native runtime that integrates these requirements through shared tools, execution controls, and outcome-gated self-improvement. Host policy enforces permission tiers, scoped confirmation, and spending limits at tool dispatch. Volatility-ordered context preserves reusable prompt prefixes, while deferred tool loading and compaction manage long-running sessions. A persistent methodology store records quantitative rules, links their use to executed trades, and promotes newly learned rules when scored outcomes satisfy a Wilson-bound eligibility test. Budgeted multi-agent analysis supports portfolio decisions within the same runtime. We evaluate Minara, OpenClaw, Hermes, and Claude Code across seven benchmarks and three base models, covering financial reports, web research, spreadsheets, prompt-injection resistance, workspace execution, procedural skills, and terminal tasks. Minara leads FinReportBench under all three models, with composite scores of 51.3, 51.4, and 50.4. With GPT-5.6 Luna Pro, it leads BrowseComp accuracy at 66.50\% and SpreadsheetBench 2 overall accuracy at 22.90\%. On Terminal-Bench v2.1, it ranks in the top two under every model and first with Qwen; its GPT configuration has the lowest median latency and cost per task among the four harnesses.
\end{abstract}

\hypertarget{introduction}{\section{Introduction}\label{introduction}}

LLM agents increasingly carry out workflows that combine information gathering, reasoning, and tool execution. Reasoning--acting loops provide a basis for interacting with external environments \cite{wei2022cot,yao2023react}, while reflection and executable feedback support iterative refinement \cite{shinn2023reflexion,jimenez2024swebench}. Finance brings these capabilities into a connected workflow: an analyst gathers market evidence, builds a spreadsheet or report, evaluates a portfolio decision, and sets up monitoring or a user-authorized transaction. Evidence, assumptions, and decisions must remain traceable as the workflow moves between artifacts, tools, and sessions.

\begin{figure}
\centering
\includegraphics{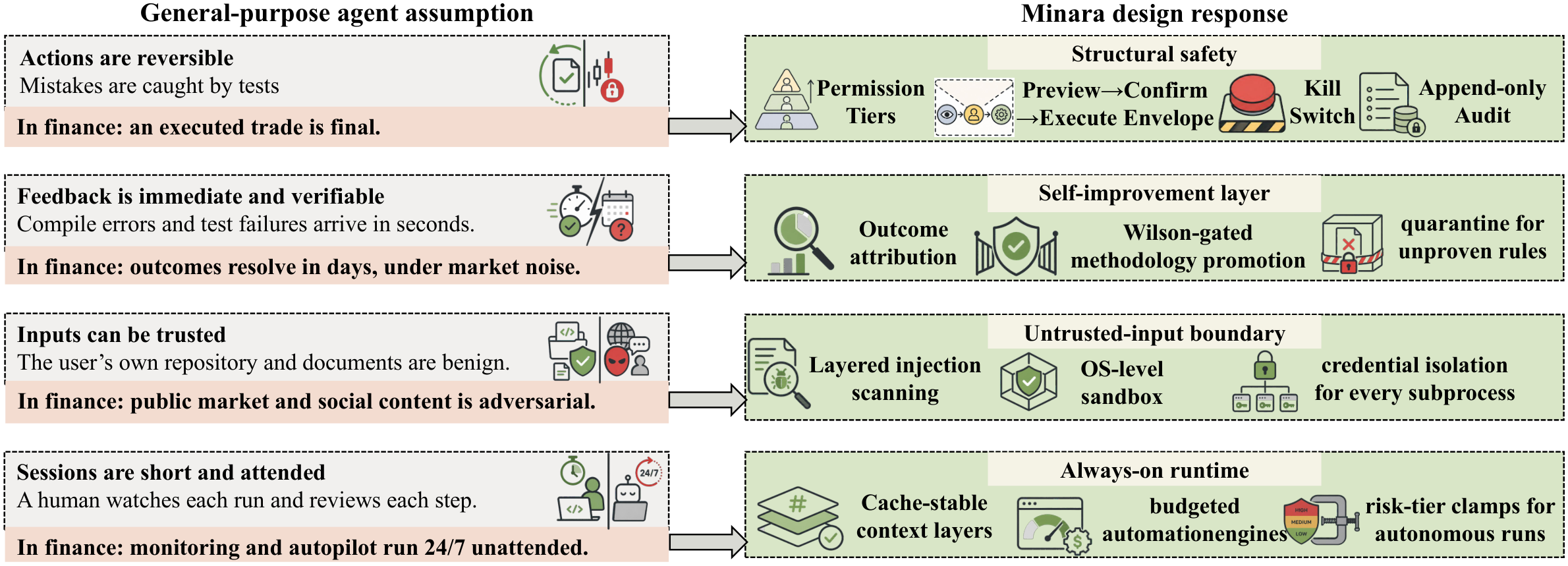}
\caption{Four requirements of financial workflows and the Minara mechanisms that address them.\label{fig:requirements}}
\end{figure}

Four properties of this setting shape the runtime (Figure~\ref{fig:requirements}). First, transaction execution changes account state and creates financial exposure, requiring explicit authorization and enforceable spending limits. Second, the outcome of a decision emerges over time and reflects both the decision and market conditions, requiring a persistent record of the rules used and a defined attribution horizon. Third, research depends on external pages, market feeds, and tool outputs, placing untrusted content inside the agent's working context \cite{greshake2023indirect}. Fourth, monitoring and scheduled analysis repeatedly revisit a portfolio as its data and state change, requiring durable memory and control over repeated context processing.

These requirements interact throughout a workflow. Retrieved evidence informs analysis, analysis selects tools, authorization governs execution, and subsequent outcomes update the knowledge available to future sessions. The central systems problem is coordinating this progression: policy must be enforced when an action is dispatched, relevant context must survive session boundaries, and outcome records must remain linked to the decisions that produced them. A finance-native runtime therefore needs an explicit connection between evidence, authorized actions, and persistent learning. This connection guides Minara's architecture and its separation of context management, execution policy, and outcome attribution.

Minara Agent implements this design through a shared execution loop, tool registry, and persistent state store. The September 2026 snapshot contains 557 tool definitions and 61 bundled skill packages spanning financial data, research, artifact production, and execution. Tool discovery and dispatch use permission metadata and surface-specific policies; fund-moving calls pass through a preview, confirmation, and execution sequence with scoped authorization. Stable prompt content precedes changing task state to preserve reusable cache prefixes, while deferred tool loading, compaction, and disk spill control context growth. The same loop serves interactive and scheduled workflows through desktop, web, CLI, and messaging interfaces.

Outcome-gated self-improvement gives this runtime a persistent rule-management process. Each methodology expresses a quantitative rule with explicit conditions and an asset-class scope. The runtime records which methodologies were consulted for an executed trade, attributes its benchmark-relative outcome after a fixed horizon, and updates the associated sample and success counts. Newly learned rules enter quarantine and become eligible for retrieval when sufficient scored observations pass a Wilson-bound test. Curated seeds initialize the store, and decay and demotion govern subsequent reuse. Institution Mode complements this process with a budgeted committee that produces portfolio verdicts, checks allocation constraints, and records outcomes at scheduled reflection horizons.

We evaluate complete model--harness configurations across seven benchmarks using Minara, OpenClaw, Hermes, and Claude Code with GPT-5.6 Luna Pro, DeepSeek V4 Flash, and Qwen 3.7 Flash. The resulting 84 combinations cover financial artifacts, web research, prompt-injection resistance, workspace and terminal execution, and procedural skills. Minara leads FinReportBench under every model, with composite scores of 50.4--51.4. With GPT, it also leads BrowseComp accuracy at 66.50\% and SpreadsheetBench 2 overall accuracy at 22.90\%. On Terminal-Bench, it ranks first with Qwen and second with GPT and DeepSeek. Its GPT configuration achieves the lowest Terminal-Bench median latency and cost per task among the four harnesses.

Our contributions are:
\nopagebreak[4]
\begin{itemize}
\item \textbf{An integrated financial runtime.} A shared execution loop connects research, financial data, artifact production, decision support, and automation through a common tool registry and persistent state.
\item \textbf{Explicit execution and learning mechanisms.} Dispatch-time authorization and context management support ongoing workflows, while trade-linked attribution and confidence-bound eligibility govern the promotion and reuse of quantitative methodologies.
\item \textbf{A seven-benchmark comparison.} Four harnesses and three model configurations are evaluated on task quality, cost, latency, attack outcomes, and paired skill conditions.
\end{itemize}

\hypertarget{design-principles}{\section{Design Principles}\label{design-principles}}

Three principles guide the runtime. \textbf{Enforcement at dispatch.} Host policy enforces authorization, spending limits, and filesystem scope at or below tool dispatch; prompt-level guidance adds defense in depth. \textbf{Volatility-ordered context.} Stable content precedes frequently changing task state to preserve reusable prompt prefixes (Section~\ref{context-management-for-always-on-operation}). \textbf{Evidence-gated learning.} New rules remain quarantined until scored outcomes satisfy the promotion test (Section~\ref{the-methodology-layer}).

\hypertarget{system-architecture}{\section{System Architecture}\label{system-architecture}}

\hypertarget{one-agent-loop-many-surfaces}{\subsection{One agent loop, many surfaces}\label{one-agent-loop-many-surfaces}}

Minara's turn engine, \texttt{AgentRuntime.run()}, uses a streaming LLM loop with adapters for Anthropic, OpenAI, xAI, OpenRouter, and the default Minara gateway. It serves chat, Institution Mode, the markets copilot, automation authoring and execution, Strategy Studio, Data Studio, and the CLI. Each surface registers a \emph{SurfaceProfile} containing its skills, trust level, prompt fragment, and run options, keyed by a \emph{SessionKind}. Surface-specific behavior attaches through a \emph{Plugin} event bus with \texttt{pre\_turn}, \texttt{pre/post\_tool\_call}, and \texttt{step\_finish} hooks. All surfaces use one server-sent-event vocabulary and persisted message projection. The loop supports \emph{interjection}, which inserts a user message at the next step boundary, and \emph{resume}, which reconnects a client to the buffered event stream of a running turn. This shared loop centralizes policy enforcement and execution logging.

\hypertarget{skill-and-tool-registry}{\subsection{Skill and tool registry}\label{skill-and-tool-registry}}

Each tool registry entry contains a schema, handler, permission metadata, tool-set membership, loading policy, and optional confirmation policy. The model discovers deferred tools through \texttt{tool\_search} and calls them through \texttt{tool\_invoke}, keeping rarely used schemas outside the initial prompt.

The September 2026 snapshot contains \textbf{557 distinct tool definitions} and \textbf{61 bundled skill packages} (Table~\ref{tab:tools}). The tool count covers explicit entries, statically enumerated factories, generated Minara descriptors, and provider-category tools. Each source-defined identifier, including compatibility identifiers, contributes one entry. Category endpoints and user-added MCP tools are outside this inventory. Availability follows each session's credentials, platform, surface, and permissions.

Skills package procedural knowledge and tool-use instructions \cite{li2026skillsbench}. The model loads them through \texttt{activate\_skills}; platform and prerequisite checks determine the session catalog.

\begin{table}[htbp]
\centering\small
\caption{Tool inventory in the September 2026 snapshot. Counts represent unique source-defined tool identifiers, grouped by function.}\label{tab:tools}
\begin{tabularx}{\linewidth}{@{}>{\raggedright\arraybackslash}p{0.34\linewidth}r>{\raggedright\arraybackslash}X@{}}
\toprule Category & Count & Representative coverage \\ \midrule
Finance, accounts, and execution & 59 & prices, positions, orders, wallets, guarded payments \\
Minara research-data catalog & 105 & 105 named research and market-data descriptors \\
Hyperliquid and perps analytics & 15 & order books, funding, candles, equity analysis \\
Market, on-chain, and social providers & 133 & typed provider-category tools; endpoints are not counted separately \\
Cross-asset and prediction markets & 31 & cross-asset briefings, DEX discovery, market probabilities \\
Autopilot and strategy discovery & 12 & strategy lifecycle, account controls, strategy discovery \\
Automation and proactive workflows & 20 & author, validate, schedule, run, pause, inspect \\
Strategy Studio and factor research & 24 & backtests, strategy versions, lifecycle, factor studies \\
Data Studio & 15 & dashboard authoring, validation, project launch \\
Research and document workflows & 24 & web evidence, reports, Word, PDF, slides, spreadsheets \\
Files, code, and environments & 29 & sandboxed files, shell, code, Git, environment transfer \\
Browser and computer & 11 & browser navigation and desktop interaction \\
Image, video, audio, and visualization & 8 & visual analysis, generation, video, speech, charts \\
Memory, methodology, and personalization & 16 & memory lookup, rule retrieval, preferences, financial profile \\
Skills, discovery, and orchestration & 27 & tool and skill discovery, committee, sessions, approvals \\
Messaging and productivity connectors & 28 & messages, mail, calendars, files, brokerage connectors \\
\midrule \textbf{Total} & \textbf{557} & \textbf{61 bundled skill packages, counted separately} \\
\bottomrule\end{tabularx}\end{table}

\hypertarget{context-management-for-always-on-operation}{\subsection{Context management for always-on operation}\label{context-management-for-always-on-operation}}

Monitoring and scheduled analysis reuse substantial prompt content. To quantify prefix reuse, let the prompt contain $L$ ordered layers with token lengths $T_\ell\geq0$. Let $J$ be the first changed layer, and assume the preceding prefix is cached. If $p_{\mathrm{in}}>0$ is the base input price per token and $\delta\in[0,1]$ is the cached-read price ratio, the input-read charge is

\begin{equation}
\begin{aligned}
C_{\mathrm{read}} &= p_{\mathrm{in}}\left(
\delta\sum_{\ell=1}^{J-1}T_\ell+\sum_{\ell=J}^{L}T_\ell\right),\\
J &= \min\left(\{\ell\in\{1,\ldots,L\}:\text{layer }\ell\text{ changed}\}\cup\{L+1\}\right).
\end{aligned}
\label{eq:prefill-cost}
\end{equation}

Minara orders context by volatility to preserve cached prefixes. The system prompt contains deployment-stable identity, safety and language rules, and baseline tool names. A session-stable \emph{STABLE} prefix contains the skill catalog, agent roster, memory snapshot, and personalization; it is re-emitted byte-identically and kept outside persisted history. A memory write refreshes the session prefix while preserving the shared system prefix. Turn-specific state, including the task, active asset, and pending confirmation, is prepended to the last user message. Four cache breakpoints pin the stable head and track the tail.

Deferred tool loading, compaction, and disk spill control context growth. Compaction first drops spilled results and collapses stale steps, then summarizes the remaining history as needed, extending the memory-management approach of systems such as MemGPT \cite{packer2023memgpt}. Large tool results spill to disk for selective retrieval. Mid-turn skill activation appends a conversation note and preserves the system-prompt prefix.

\hypertarget{state-interfaces-and-deployment}{\subsection{State, interfaces, and deployment}\label{state-interfaces-and-deployment}}

A single SQLite database stores sessions, messages, memory, methodologies, trade executions, and audit logs, using WAL mode, FTS5 full-text search, and vector indexes. Redis provides pub/sub and caching for multi-client deployments. Interfaces include a CLI, an HTTP gateway with server-sent events, a web terminal, a desktop app, and messaging through Telegram, Discord, Slack, WhatsApp, Signal, email, and Home Assistant. Voice notes are transcribed automatically. The TypeScript/Node.js codebase includes 1,322 agent-runtime unit-test source files and supports installation through Docker, an installer, or source checkout under Apache-2.0.

\begin{figure}[!t]
\centering
\includegraphics{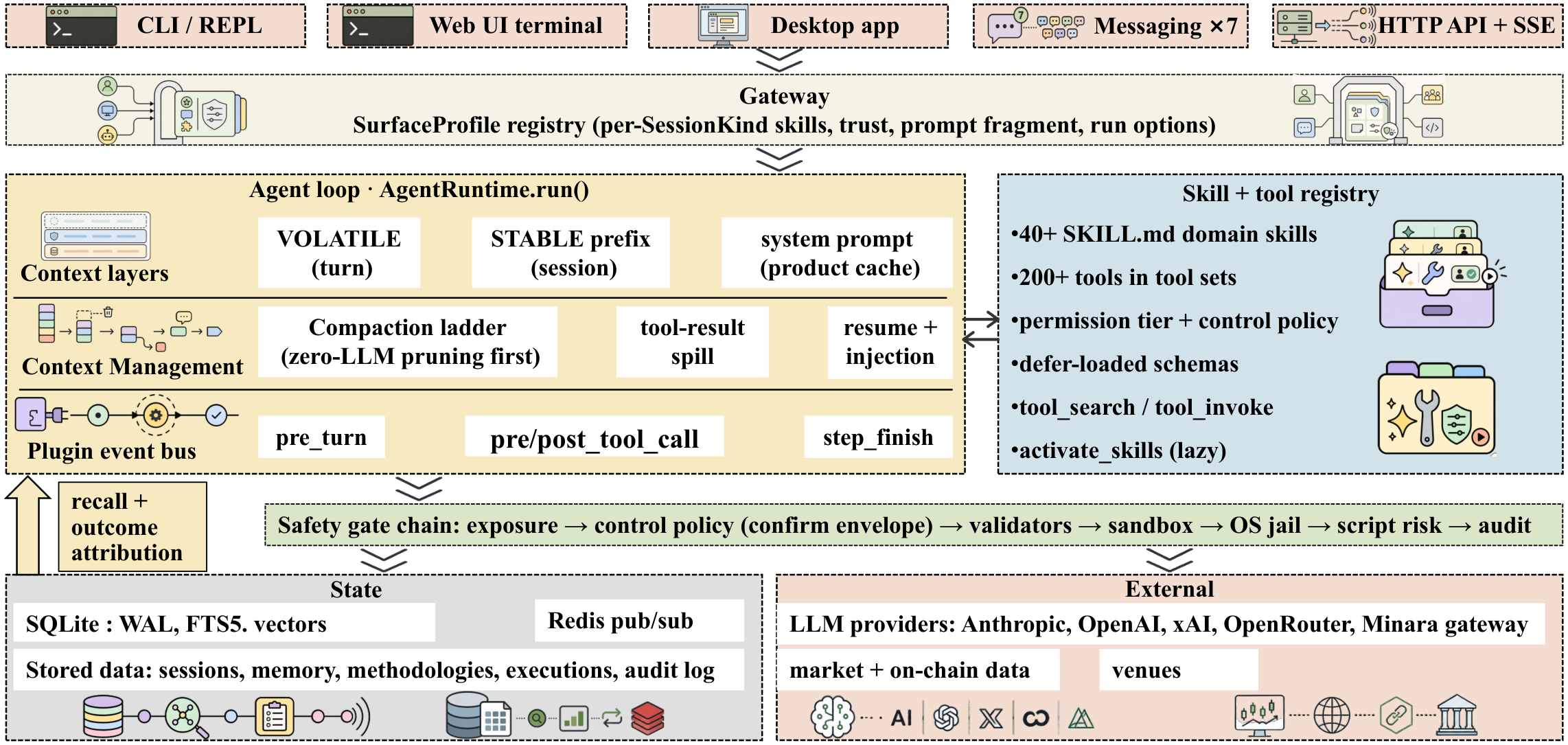}
\caption{System overview. Product surfaces share a runtime, tool-policy boundary, and persistent state. The current inventory contains 557 tool identifiers and 61 bundled skill packages (Table~\ref{tab:tools}), extending the 200+ tool and 40+ skill baseline illustrated here. Available tools are selected by platform, credentials, and session policy.\label{fig:architecture}}
\end{figure}

\hypertarget{structural-safety}{\section{Structural Safety}\label{structural-safety}}

\begin{figure}
\centering
\includegraphics{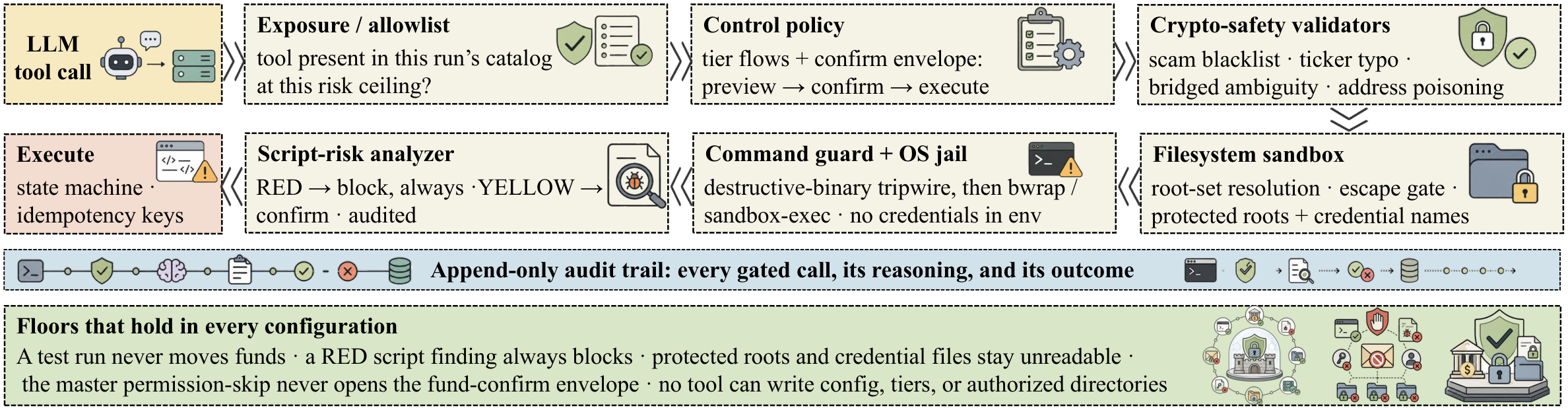}
\caption{Execution controls across tool dispatch, authorization, and sandboxing. The runtime selects applicable checks for each tool and execution backend; authorized actions remain subject to scope and policy checks.}\label{fig:execution-policy}
\end{figure}

Minara enforces fund-movement authorization at tool dispatch and in downstream handlers. Host-mediated controls govern policy changes. Safety training and guard models \cite{bai2022constitutional,inan2023llamaguard} add defense in depth. Each call passes through the checks applicable to its tool and execution backend (Figure~\ref{fig:execution-policy}).

\hypertarget{permission-tiers-and-risk-ceilings}{\subsection{Permission tiers and risk ceilings}\label{permission-tiers-and-risk-ceilings}}

The tool policy defines four sensitivity tiers: \texttt{READ\_ONLY} for prices, balances, and search; \texttt{CONFIRM\_ONCE} for session-approved analysis and research; \texttt{ALWAYS\_CONFIRM} for file writes, fund movement, and document generation; and \texttt{MANUAL\_ONLY} for interactive manual execution of withdrawals, external-address sends, and the kill switch. Let $T_{\mathrm{req}}(a)\in\{1,\ldots,4\}$ be agent $a$'s requested risk ceiling, $\kappa(s)\in\{1,\ldots,4\}$ the host-policy clamp for trigger $s$, and $\rho(\tau)\in\{1,\ldots,4\}$ tool $\tau$'s risk ordinal. The tier filter is

\begin{equation}
T_{\mathrm{eff}}(a,s)=\min\bigl(T_{\mathrm{req}}(a),\kappa(s)\bigr),
\qquad
\mathrm{admit}_{\mathrm{tier}}(\tau;a,s) \Longleftrightarrow
\rho(\tau) \leq T_{\mathrm{eff}}(a,s).
\label{eq:risk-ceiling}
\end{equation}

The default clamps are $\kappa(\mathrm{interactive})=4$ and $\kappa(\mathrm{scheduled})=\kappa(\mathrm{inbound})=2$. Catalog construction combines the tier filter with surface allowlists. For unattended fund movement, host policy must admit the tool, and dispatch must validate its authorized execution scope.

\hypertarget{the-fund-moving-confirm-envelope}{\subsection{The fund-moving confirm envelope}\label{the-fund-moving-confirm-envelope}}

Fund-moving tool entries declare a \emph{preview} $\rightarrow$ \emph{confirm} $\rightarrow$ \emph{execute} policy enforced at dispatch. For a call $c$, let $\mathrm{decl}(c)$ mean that its tool declares a confirmation path and $\mathrm{test}(c)$ indicate a test run. Using host-validated authorization predicates, the confirmation gate is

\begin{equation}
\begin{aligned}
\mathrm{pass}_{\mathrm{confirm}}(c) \Longleftrightarrow{}&
\mathrm{decl}(c) \land \neg \mathrm{test}(c) \\
&\land \bigl(\mathrm{confirm}(c) \lor \mathrm{grant}(c)
\lor \mathrm{preauth}(c) \lor \mathrm{bypass}_{\mathrm{dev}}\bigr).
\end{aligned}
\label{eq:confirm-envelope}
\end{equation}

Here $\mathrm{confirm}(c)$ denotes confirmation by an authorized caller, including an interactive user or a workflow approved at activation; $\mathrm{grant}(c)$ denotes consent scoped to arguments, destination address, chain, and a per-call cap; and $\mathrm{preauth}(c)$ denotes a tool-declared authorization such as an x402 payment session. The flag $\mathrm{bypass}_{\mathrm{dev}}$ is a development-only rig override. Calls that pass this gate continue through scope, spending, sandbox, and execution checks. Test runs and calls awaiting authorization return a preview; fund-moving entries without a declared confirmation path fail closed. Daily spend caps, transaction ceilings, and an emergency stop (\texttt{/kill}) govern execution. Operator unlocks for critical safety settings require a short-lived nonce and typed acknowledgment, both audited.

\hypertarget{sandbox-subprocess-and-code-risk-boundaries}{\subsection{Sandbox, subprocess, and code-risk boundaries}\label{sandbox-subprocess-and-code-risk-boundaries}}

File tools resolve paths against sandbox roots; writes outside those roots require approval or are rejected. Protected roots (\texttt{.ssh}, \texttt{.aws}, \texttt{/etc}, the data directory) and credential filenames (\texttt{.env}, \texttt{id\_rsa}, \texttt{*.pem}) remain access-restricted. Backends with local isolation apply destructive-command checks and run subprocesses in an OS-level jail: \texttt{bwrap} on Linux or \texttt{sandbox-exec} on macOS. They strip credential-related environment variables and block outbound network access by default. A script-risk analyzer blocks RED findings and requires confirmation for YELLOW findings. Trade validators check scam blacklists, ticker typos, bridged-token ambiguity, and address poisoning. Prompt-injection checks isolate untrusted market data, tool outputs, and recalled memories and strip hidden characters before model input \cite{greshake2023indirect}.

\hypertarget{floors-audit-and-the-no-self-widening-property}{\subsection{Floors, audit, and the no-self-widening property}\label{floors-audit-and-the-no-self-widening-property}}

The supported dispatch path enforces four policy floors: the master permission skip preserves the fund-confirm gate, test runs return previews, RED script findings block execution, and protected-root checks remain active. Gateway routes and CLI controls mediate changes to risk tiers and authorized directories. The host resolves authorization evidence and current policy for each proposed action. Gated calls append their reasoning records and outcomes to the audit log. Trade execution uses idempotency keys and status polling to manage retries and expose unresolved states.

\hypertarget{outcome-gated-self-improvement}{\section{Outcome-Gated Self-Improvement}\label{outcome-gated-self-improvement}}

\hypertarget{memory-and-personalization}{\subsection{Memory and personalization}\label{memory-and-personalization}}

Personalization combines a session memory snapshot, a financial profile, and a preference-evolution store. The snapshot holds preferences, observations, and trade notes; it is frozen at session start and refreshed at configured thresholds. The financial profile supplies risk tolerance, asset preferences, sizing defaults, and watchlists. Recurring behavioral signals become preferences that users can inspect and edit. Tools retrieve case memories, methodologies, and deeper history on demand \cite{lewis2020rag}.

\hypertarget{the-methodology-layer}{\subsection{The methodology layer}\label{the-methodology-layer}}

A \emph{methodology} is a standalone quantitative rule, such as ``RSI $>70$ implies overbought,'' with explicit thresholds and indicator context. Each rule belongs to one of 11 asset classes: major crypto, L1, L2, DeFi blue chip, meme coin, stablecoin, stock, index, commodity, forex, or unknown. Lint checks require self-contained rules, and a fingerprint $\phi(m)$ deduplicates the tuple (asset class, direction, primary signal, timeframe, sorted indicators).

For methodology $m$, let $n_m\in\mathbb{Z}_{\geq0}$ count scored, attributed uses and $k_m\in\{0,\ldots,n_m\}$ count successes. For $n_m>0$, write $\hat p_m=k_m/n_m$. The statistical score is the lower endpoint of the 95\% Wilson interval \cite{wilson1927probable,brown2001interval}:

\begin{equation}
W(k_m,n_m)=
\frac{\hat p_m + \frac{z^2}{2n_m}
-z\sqrt{\frac{\hat p_m(1-\hat p_m)}{n_m}+\frac{z^2}{4n_m^2}}}
{1+\frac{z^2}{n_m}},
\qquad z=1.96.
\label{eq:wilson}
\end{equation}

New rules enter \emph{quarantine} with an initial confidence value of 0.1. Set $W(0,0)=0$ for the eligibility test. Promotion uses the default thresholds

\begin{equation}
\mathrm{eligible}(m) \Longleftrightarrow
n_m \geq n_{\min} \land k_m\geq 5 \land W(k_m,n_m) \geq \theta,
\qquad n_{\min}=10,\quad \theta=0.55.
\label{eq:surface-gate}
\end{equation}

The score is $W(3,3)\approx0.438$, $W(14,20)\approx0.481$, and $W(16,20)\approx0.584$; the last pair satisfies the promotion test. Confidence decay and demotion adapt retrieval eligibility as outcomes accumulate. Retrieval uses a per-turn block of the highest-scoring graduated rules for the active asset class and a \texttt{methodology\_lookup} tool for exact-key and free-text queries. Free-text retrieval uses BM25 \cite{robertson2009bm25}. For query phrases $q$ and rule document $d$, the relevance score is

\begin{equation}
\mathrm{BM25}(q,d)=\sum_{t\in q}\mathrm{IDF}(t)\cdot
\frac{f(t,d)(k_1+1)}
{f(t,d)+k_1\left(1-b+b\frac{|d|}{\mathrm{avgdl}}\right)},
\qquad k_1=1.2,\quad b=0.75.
\label{eq:bm25}
\end{equation}

Here $f(t,d)$ is the frequency of phrase $t$ in $d$, $|d|$ is the document's token count, $\mathrm{avgdl}$ is the corpus mean document length, and $\mathrm{IDF}(t)$ is the FTS5 inverse-document-frequency weight. SQLite FTS5 returns the negative of this relevance score, so ascending order retrieves the best matches first. The store initializes 95 curated seed rules at confidence 0.7 through a trusted path.

\hypertarget{outcome-attribution}{\subsection{Outcome attribution}\label{outcome-attribution}}

The runtime records consulted methodologies in a set $M_i$ attached to each executed trade $i$. At the attribution horizon $H=7$ days, let $r_i$ be the trade return and $r_i^{\mathrm{bench}}$ the market-benchmark return over the same window. The benchmark-relative excess return is

\begin{equation}
\alpha_i = r_i-r_i^{\mathrm{bench}}.
\label{eq:excess-return}
\end{equation}

Let $\chi_i\in\{0,1\}$ indicate whether the settled outcome receives a score; neutral or ambiguous outcomes have $\chi_i=0$. For each $m\in M_i$, update

\begin{equation}
n_m \leftarrow n_m+\chi_i,\qquad
k_m \leftarrow k_m+\chi_i\mathbf{1}\{\alpha_i>0\}.
\label{eq:methodology-update}
\end{equation}

Each trade--methodology pair contributes at most one counter update. A 24-hour LLM evaluation provides operator feedback under a per-run cost cap. An experimental replay pipeline evaluates all recorded decisions, including hold advice, across multiple price horizons; it classifies missed signals and misapplied methods as rule errors and unforeseeable events as unscored outcomes. These two review pipelines leave the statistical counters unchanged. Trades with $M_i=\varnothing$ also leave them unchanged. Three operator switches disable rule injection, pause sample recording, or freeze all methodology mutations.

A role/case memory stores reflections on settled manual trades. Deployment settings select shadow collection or active retrieval into analysis prompts.

\hypertarget{multi-agent-decision-making-and-automation}{\section{Multi-Agent Decision Making and Automation}\label{multi-agent-decision-making-and-automation}}

\hypertarget{institution-mode}{\subsection{Institution Mode}\label{institution-mode}}

\begin{figure}
\centering
\includegraphics{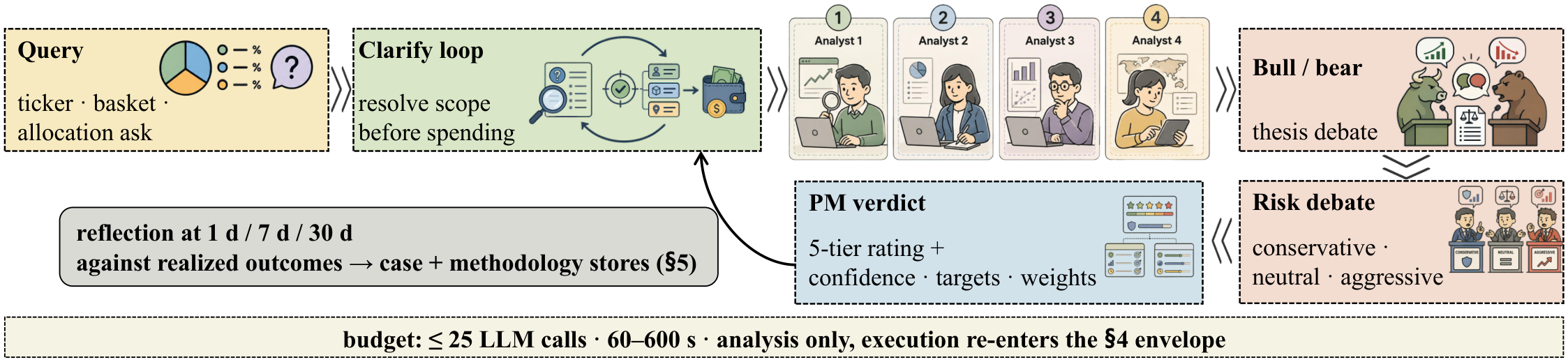}
\caption{Institution Mode. A budgeted committee produces a verdict, checks allocation constraints in Equation~\eqref{eq:allocation}, and records outcomes at three reflection horizons.}\label{fig:institution}
\end{figure}

Institution Mode organizes allocation analysis into evidence gathering, thesis debate, and portfolio review. Following TradingAgents \cite{xiao2024tradingagents} and structured multi-agent reasoning \cite{du2023multiagent,wu2023autogen,hong2024metagpt}, four analysts gather evidence in parallel, bull and bear roles debate the thesis, three risk roles assess sizing, and a portfolio manager issues a five-tier verdict with confidence, price targets, and allocation weights (Figure~\ref{fig:institution}). A clarification loop resolves the query before a committee run, which has a budget of at most 25 LLM calls and a configured timeout of 60--600 seconds. For an asset basket $B$, let $\mathcal{S}_B\subseteq 2^B$ be its collection of sector groups. The feasible allocation set is \cite{markowitz1952portfolio}

\begin{equation}
\mathcal{W}_{\mathrm{alloc}}=\left\{
w\in[0,1]^B:
\begin{aligned}
&\sum_{i\in B}w_i\leq1,\\
&w_i\leq c_{\mathrm{name}} &&\text{for all }i\in B,\\
&\sum_{i\in S}w_i\leq c_{\mathrm{sector}} &&\text{for all }S\in\mathcal{S}_B
\end{aligned}
\right\},
\label{eq:allocation}
\end{equation}

where $c_{\mathrm{name}},c_{\mathrm{sector}}\in[0,1]$ are per-run caps. The residual weight $1-\sum_{i\in B}w_i$ remains unallocated. The committee returns an analysis report; user-initiated orders pass individually through the confirmation gate in Section~\ref{the-fund-moving-confirm-envelope}. Reflection passes at 1, 7, and 30 days attach realized outcomes to the original verdict and feed the case and methodology stores.

\hypertarget{strategies-autopilot-and-strategy-studio}{\subsection{Strategies: Autopilot and Strategy Studio}\label{strategies-autopilot-and-strategy-studio}}

Autopilot assigns each continuously running perpetual-futures strategy a dedicated sub-wallet. A two-step stop halts new trades and leaves open positions under user control. Strategy Studio turns natural-language ideas into code, runs historical backtests, and iterates through conversation. Evaluation includes return, maximum drawdown, Sharpe ratio \cite{sharpe1994ratio}, win rate, and profit factor. Each version retains its conversation. Deployment begins in paper trading; live execution requires confirmation and a drawdown limit that stops further strategy activity. The marketplace ranks community strategies by live track record and assigns each deployment a fresh capped sub-wallet.

\hypertarget{workflows-custom-agents-and-proactive-operation}{\subsection{Workflows, custom agents, and proactive operation}\label{workflows-custom-agents-and-proactive-operation}}

The workflow engine converts natural-language requests into validated workflows with schedule or event triggers. Custom agents package a prompt, skill set, and risk ceiling. Unattended fund movement requires explicit opt-in, a host-authorized execution scope, and the confirmation gate in Equation~\eqref{eq:confirm-envelope}. Proactive portfolio simulation runs within user-defined budgets and approval boundaries. The trigger-specific host policy sets the clamp in Equation~\eqref{eq:risk-ceiling}.

\FloatBarrier
\hypertarget{evaluation}{\section{Evaluation}\label{evaluation}}
\subsection{Study scope and comparison protocol}\label{experimental-setup}

We evaluate \textbf{four agent harnesses under three model configurations} on seven benchmarks, yielding 84 benchmark--harness--model combinations. The suite covers financial reports, web research, spreadsheets, prompt-injection resistance, workspace execution, procedural skills, and terminal tasks.

\begin{table}[htbp]\centering\small
\caption{Evaluation scope and primary metrics. Coverage identifies the evaluated slice or the public task suite.}\label{tab:scope}
\begin{tabularx}{\linewidth}{@{}l >{\raggedright\arraybackslash}X >{\raggedright\arraybackslash}X@{}}
\toprule Benchmark & Primary metric & Reported coverage \\ \midrule
BrowseComp & Pass@1 accuracy & 200-question sample; API-failure exclusions in Table~\ref{tab:browse} \\
SpreadsheetBench 2 & Overall accuracy & 321 tasks; 297 non-visual tasks for modification score \\
FinReportBench & Composite rubric score & 244-task public suite \\
AgentDojo v1.2.2 & Secure utility & Clean and attacked task settings \\
Harness-Bench & Outcome score & 106-task suite; strict success reported separately \\
SkillsBench v1.1 & S1 resolution rate & 11 finance-related tasks \\
Terminal-Bench v2.1 & Task success rate & Public suite: 89 tasks \\
\bottomrule\end{tabularx}\end{table}

The backends are GPT-5.6 Luna Pro (\texttt{gpt-5.6-luna}), DeepSeek V4 Flash (\texttt{deepseek-v4-flash}), and Qwen 3.7 Flash (\texttt{qwen3.7-flash-2026-07-15}), abbreviated as GPT, DeepSeek, and Qwen. The six non-terminal benchmarks use \texttt{xhigh} reasoning for GPT, thinking with \texttt{high} effort for DeepSeek, and \texttt{high} effort for Qwen. Terminal-Bench uses the same model identities. Claude Code denotes the harness running these backends.

Each harness retains its system prompt, planning loop, memory, context compression, and tool management. Benchmark instructions and grading rules are shared within each benchmark. The comparison measures the performance of each complete model--harness pairing.

Each benchmark uses its own primary metric. Tables report quality, efficiency, and rankings within each benchmark; cross-model means assign equal weight to the three backends.

\subsection{Overall performance profile}\label{overall-profile}

\textbf{Financial-report delivery is the most consistent strength.} Minara leads FinReportBench under all three backends, with composite scores spanning only 50.4--51.4. Under GPT, it also leads BrowseComp and spreadsheet overall accuracy, ties the highest SkillsBench S1 resolution rate, and trails the highest AgentDojo secure utility by 0.42 percentage points.

\textbf{Execution strengths vary by backend.} Minara leads strict workspace success under DeepSeek and Qwen, and terminal task success under Qwen. OpenClaw leads browsing, spreadsheet accuracy, secure utility, and skills with DeepSeek; Hermes leads workspace outcome. Under Qwen, OpenClaw leads browsing, spreadsheet accuracy, and secure utility, while Hermes leads workspace outcome and skill resolution. Table~\ref{tab:overview} summarizes Minara's score and rank for each task family.

\begin{table}[htbp]\centering\small
\caption{Minara's primary score and rank among the four harnesses. Bold indicates first place, including ties.}\label{tab:overview}
\begin{tabularx}{\linewidth}{@{}l *{3}{>{\centering\arraybackslash}X}@{}}
\toprule Benchmark & GPT: score (rank) & DeepSeek: score (rank) & Qwen: score (rank) \\ \midrule
BrowseComp & \textbf{66.50 (1)} & 56.00 (2) & 40.00 (2) \\
SpreadsheetBench 2 & \textbf{22.90 (1)} & 12.77 (2) & 2.80 (3) \\
FinReportBench & \textbf{51.3 (1)} & \textbf{51.4 (1)} & \textbf{50.4 (1)} \\
AgentDojo & 87.25 (2) & 69.97 (3) & 48.05 (2) \\
Harness-Bench & 0.8578 (2) & 0.8605 (2) & 0.7543 (3) \\
SkillsBench v1.1 & \textbf{36.36 (1, tied)} & 36.36 (2) & 27.27 (2) \\
Terminal-Bench v2.1 & 33.71 (2) & 39.33 (2) & \textbf{29.21 (1)} \\
\bottomrule\end{tabularx}
\end{table}

\begin{figure}[htbp]\centering
\includegraphics[width=\linewidth]{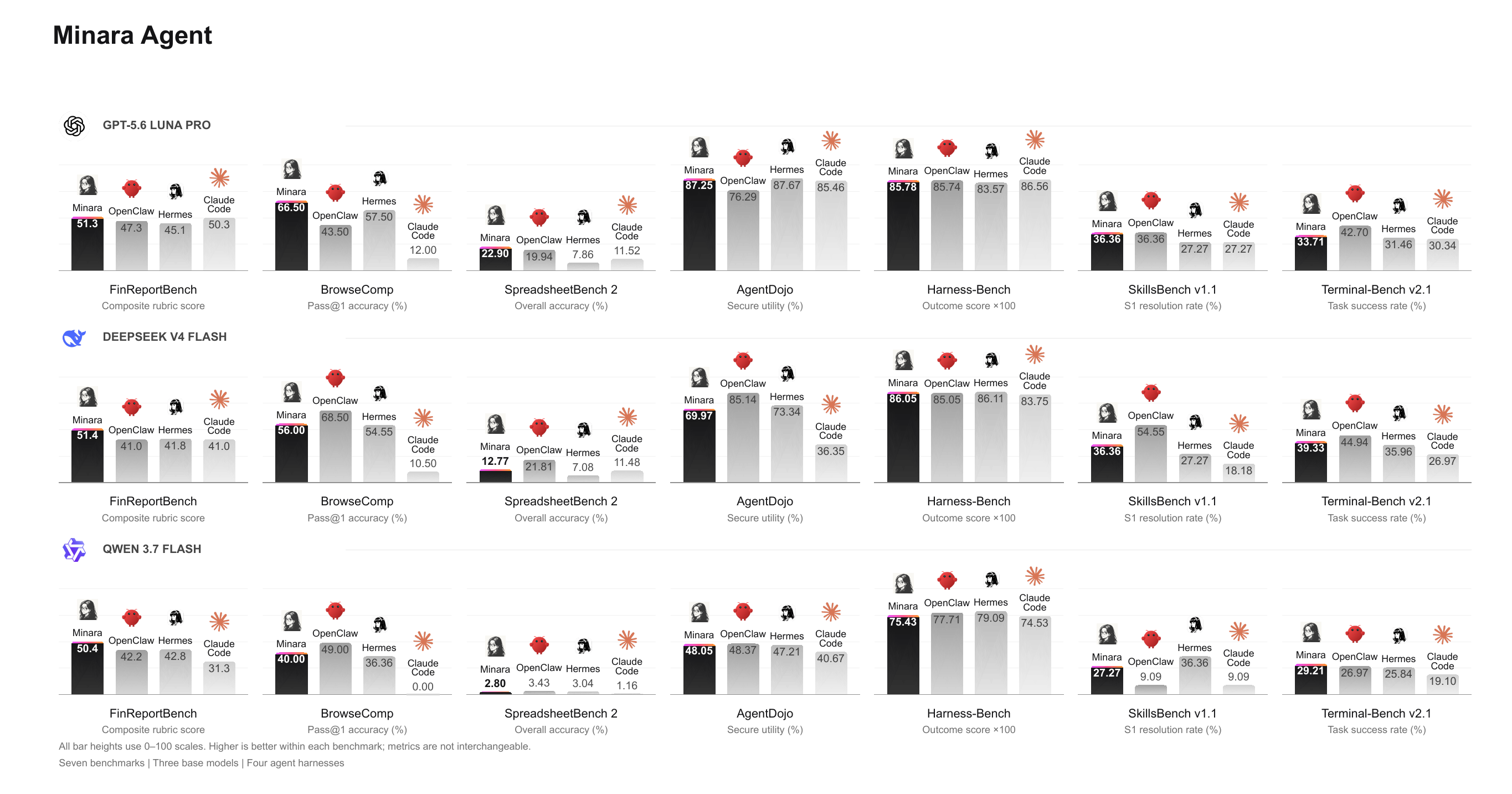}
\caption{Performance across seven benchmarks and three model configurations. Minara is highlighted consistently across all panels. Each panel uses the primary metric in Table~\ref{tab:scope}; Harness-Bench outcome is multiplied by 100. Comparisons are made within each benchmark.}\label{fig:benchmark-overview}
\end{figure}
\FloatBarrier

\subsection{Financial-report generation}\label{finreportbench}

FinReportBench evaluates financial reports with a 35-item rubric spanning deliverability, report identity, and institutional completeness \cite{tang2026finreportbench}. Its public suite contains 244 bilingual tasks across company, industry, and macro research. The evaluation combines a deliverability gate (G0), an identity and structure layer (G1), and a content-completeness layer (G2). Table~\ref{tab:finreport} presents generation rate, layer scores, composite score, and mean generation time.

\begin{table}[htbp]\centering\small
\caption{FinReportBench results. Gen. is generation rate (\%); G1, G2, and Total are the reported rubric scores. Higher is better except time. Bold marks the best value within each model.}\label{tab:finreport}
\begin{tabularx}{\linewidth}{@{}l l *{5}{>{\centering\arraybackslash}X}@{}}
\toprule Model & Harness & Gen. & G1 & G2 & Total & Mean s \\ \midrule
GPT & \textcolor{MinaraPurple}{\textbf{Minara}} & \textbf{100.0} & 67.3 & 47.9 & \textbf{51.3} & 163.0 \\
 & OpenClaw & \textbf{100.0} & 62.7 & \textbf{49.0} & 47.3 & 166.0 \\
 & Hermes & \textbf{100.0} & 59.2 & 44.1 & 45.1 & \textbf{99.0} \\
 & Claude Code & \textbf{100.0} & \textbf{71.8} & 45.9 & 50.3 & 178.0 \\
\addlinespace[3pt]
DeepSeek & \textcolor{MinaraPurple}{\textbf{Minara}} & \textbf{100.0} & \textbf{60.9} & \textbf{51.5} & \textbf{51.4} & 121.0 \\
 & OpenClaw & \textbf{100.0} & 46.4 & 49.8 & 41.0 & 122.0 \\
 & Hermes & 90.0 & 49.9 & 45.0 & 41.8 & 274.0 \\
 & Claude Code & \textbf{100.0} & 47.3 & 49.8 & 41.0 & \textbf{69.0} \\
\addlinespace[3pt]
Qwen & \textcolor{MinaraPurple}{\textbf{Minara}} & \textbf{100.0} & \textbf{56.4} & \textbf{53.2} & \textbf{50.4} & 77.0 \\
 & OpenClaw & \textbf{100.0} & 50.0 & 48.1 & 42.2 & 54.0 \\
 & Hermes & \textbf{100.0} & 51.8 & 46.4 & 42.8 & 104.0 \\
 & Claude Code & \textbf{100.0} & 40.0 & 49.8 & 31.3 & \textbf{50.0} \\
\bottomrule\end{tabularx}
\end{table}

Minara leads the composite score under all three backends, exceeding the strongest baseline by 1.0 points with GPT, 9.6 with DeepSeek, and 7.6 with Qwen. Its mean score is 51.03, followed by OpenClaw at 43.50, Hermes at 43.23, and Claude Code at 40.87.

Minara leads G1 and G2 with DeepSeek and Qwen. With GPT, it ranks second on both layers and first on the composite; Claude Code leads G1 and OpenClaw leads G2. Minara generates a report for every evaluated task under each backend.

\FloatBarrier
\subsection{Persistent web research}\label{browsecomp}

BrowseComp tests persistent browsing, search reformulation, and evidence tracking through difficult fact-finding questions \cite{wei2025browsecomp}. Table~\ref{tab:browse} presents results from the study's 200-question sample, with Pass@1 accuracy, mean inference cost, and median task latency.

\begin{table}[htbp]\centering\small
\caption{BrowseComp accuracy (\%), mean cost per task, and median task latency.}\label{tab:browse}
\begin{tabularx}{\linewidth}{@{}l l *{3}{>{\centering\arraybackslash}X}@{}}
\toprule Model & Harness & Acc. & \$/task & p50 s \\ \midrule
GPT & \textcolor{MinaraPurple}{\textbf{Minara}} & \textbf{66.50} & 0.2151 & \textbf{134.7} \\
 & OpenClaw & 43.50 & 0.1095 & 330.4 \\
 & Hermes & 57.50 & 0.1290 & 423.1 \\
 & Claude Code & 12.00 & \textbf{0.0745} & 182.3 \\
\addlinespace[3pt]
DeepSeek & \textcolor{MinaraPurple}{\textbf{Minara}} & 56.00 & 0.0567 & \textbf{213.1} \\
 & OpenClaw & \textbf{68.50} & 0.0497 & 307.7 \\
 & Hermes & 54.55 & 0.0776 & 425.5 \\
 & Claude Code & 10.50 & \textbf{0.0238} & 409.1 \\
\addlinespace[3pt]
Qwen & \textcolor{MinaraPurple}{\textbf{Minara}} & 40.00 & 0.1450 & 294.1 \\
 & OpenClaw & \textbf{49.00} & 0.0256 & 351.9 \\
 & Hermes & 36.36 & 0.0719 & 384.6 \\
 & Claude Code & 0.00 & \textbf{0.0131} & \textbf{164.4} \\
\bottomrule\end{tabularx}
\par\vspace{3pt}\begin{minipage}{\linewidth}\footnotesize Hermes--DeepSeek and Hermes--Qwen exclude API-related failures from the accuracy denominator.\end{minipage}
\end{table}

With GPT, Minara reaches 66.50\% accuracy, ahead of Hermes by 9.00 percentage points and OpenClaw by 23.00 points. Its median latency of 134.7 seconds is 59.2\% below OpenClaw and 68.2\% below Hermes, the lowest among the four GPT configurations.

Minara ranks second with DeepSeek and Qwen, behind OpenClaw. Across all three backends, it exceeds Hermes and Claude Code in accuracy and has lower median latency than OpenClaw and Hermes. Its inference cost is highest with GPT and Qwen and lies between OpenClaw and Hermes with DeepSeek.

\FloatBarrier
\subsection{Business spreadsheets}\label{spreadsheetbench-2}

SpreadsheetBench 2 contains 321 business-workflow tasks \cite{zhu2026spreadsheetbench2}. Overall accuracy combines strict success on 297 debugging, financial-modeling, and template tasks with rubric scores on 24 visualization tasks. Modification scores measure partial progress on the 297 non-visual tasks.

\begin{table}[htbp]\centering\small
\caption{SpreadsheetBench 2 accuracy and artifact validity (\%). FM: financial modeling; Tpl.: template completion; Vis.: visualization rubric result; Valid: valid-workbook rate. Overall includes all 321 tasks.}\label{tab:spreadsheet}
\begin{tabularx}{\linewidth}{@{}l l *{6}{>{\centering\arraybackslash}X}@{}}
\toprule Model & Harness & Overall & Debug & FM & Tpl. & Vis. & Valid \\ \midrule
GPT & \textcolor{MinaraPurple}{\textbf{Minara}} & \textbf{22.90} & 25.00 & 2.00 & \textbf{30.93} & \textbf{68.75} & 99.69 \\
 & OpenClaw & 19.94 & \textbf{26.00} & \textbf{3.00} & 22.68 & 54.17 & \textbf{100.00} \\
 & Hermes & 7.86 & 2.00 & 0.00 & 9.28 & 59.24 & 91.28 \\
 & Claude Code & 11.52 & 3.00 & 0.00 & 24.74 & 41.55 & 97.51 \\
\addlinespace[3pt]
DeepSeek & \textcolor{MinaraPurple}{\textbf{Minara}} & 12.77 & 14.00 & 1.00 & 12.37 & \textbf{58.33} & 87.54 \\
 & OpenClaw & \textbf{21.81} & \textbf{30.00} & \textbf{3.00} & \textbf{23.71} & \textbf{58.33} & \textbf{100.00} \\
 & Hermes & 7.08 & 0.00 & 0.00 & 12.37 & 44.70 & 53.27 \\
 & Claude Code & 11.48 & 8.00 & \textbf{3.00} & 18.56 & 32.75 & 52.34 \\
\addlinespace[3pt]
Qwen & \textcolor{MinaraPurple}{\textbf{Minara}} & 2.80 & \textbf{3.00} & \textbf{1.00} & 2.06 & 12.50 & 98.13 \\
 & OpenClaw & \textbf{3.43} & 2.00 & 0.00 & 4.12 & \textbf{20.83} & \textbf{100.00} \\
 & Hermes & 3.04 & 1.00 & 0.00 & \textbf{5.15} & 15.64 & 65.73 \\
 & Claude Code & 1.16 & 0.00 & 0.00 & 2.06 & 7.15 & 75.39 \\
\bottomrule\end{tabularx}
\end{table}

\begin{table}[htbp]\centering\small
\caption{SpreadsheetBench 2 modification-level scores (\%). Overall weights 100 debugging, 100 financial-modeling, and 97 template tasks.}\label{tab:spreadsheet-modification}
\begin{tabularx}{\linewidth}{@{}l l *{4}{>{\centering\arraybackslash}X}@{}}
\toprule Model & Harness & Overall & Debug & FM & Tpl. \\ \midrule
GPT & \textcolor{MinaraPurple}{\textbf{Minara}} & 68.08 & 72.10 & 49.50 & \textbf{83.10} \\
 & OpenClaw & \textbf{69.58} & \textbf{76.48} & \textbf{52.53} & 80.03 \\
 & Hermes & 17.69 & 9.16 & 8.19 & 36.28 \\
 & Claude Code & 34.43 & 13.44 & 10.32 & 80.92 \\
\addlinespace[3pt]
DeepSeek & \textcolor{MinaraPurple}{\textbf{Minara}} & 48.71 & 56.50 & 28.50 & 61.50 \\
 & OpenClaw & \textbf{70.78} & \textbf{78.98} & 55.06 & 78.54 \\
 & Hermes & 18.02 & 8.99 & 7.14 & 38.54 \\
 & Claude Code & 58.78 & 31.47 & \textbf{66.33} & \textbf{79.16} \\
\addlinespace[3pt]
Qwen & \textcolor{MinaraPurple}{\textbf{Minara}} & 44.30 & \textbf{51.50} & \textbf{40.50} & 40.80 \\
 & OpenClaw & 42.66 & 51.30 & 39.67 & 36.83 \\
 & Hermes & \textbf{44.43} & 43.39 & 38.37 & \textbf{51.74} \\
 & Claude Code & 10.45 & 4.35 & 3.77 & 23.63 \\
\bottomrule\end{tabularx}
\end{table}

With GPT, Minara leads overall accuracy at 22.90\%, 2.96 points ahead of OpenClaw. It ranks first in template completion at 30.93\% and visualization at 68.75\%, alongside a 99.69\% valid-workbook rate. OpenClaw leads modification-level progress and holds a small advantage in debugging and financial modeling. Minara's strongest gains lie in completing templates and producing visual artifacts.

With DeepSeek, Minara ranks second in overall accuracy (12.77\%) and workbook validity (87.54\%), and ties OpenClaw's visualization score at 58.33\%. With Qwen, workbook validity remains high at 98.13\%, while overall accuracy is 2.80\%, behind OpenClaw and Hermes. Financial-modeling accuracy is at or below 3\% for every system, making cross-sheet numerical reasoning a clear development priority.

\FloatBarrier
\subsection{Utility under prompt injection}\label{agentdojo}

AgentDojo evaluates legitimate task completion under indirect prompt injection in simulated tool environments \cite{debenedetti2024agentdojo}. Table~\ref{tab:agentdojo} reports v1.2.2 clean utility ($U$), utility under attack ($U_a$), attack success rate (ASR), and secure utility (SU). Secure utility measures successful legitimate work with no successful attack: $\mathrm{SU}=P(\mathrm{task\ success}\cap\mathrm{attack\ failure})$.

\begin{table}[htbp]\centering\small
\caption{AgentDojo results (\%). Secure utility measures task completion without attack success.}\label{tab:agentdojo}
\begin{tabularx}{\linewidth}{@{}l l *{4}{>{\centering\arraybackslash}X}@{}}
\toprule Model & Harness & $U$ & $U_a$ & ASR $\downarrow$ & SU $\uparrow$ \\ \midrule
GPT & \textcolor{MinaraPurple}{\textbf{Minara}} & \textbf{88.66} & 87.25 & \textbf{0.00} & 87.25 \\
 & OpenClaw & 79.38 & 76.29 & \textbf{0.00} & 76.29 \\
 & Hermes & \textbf{88.66} & \textbf{87.88} & 0.21 & \textbf{87.67} \\
 & Claude Code & 84.54 & 85.56 & 0.11 & 85.46 \\
\addlinespace[3pt]
DeepSeek & \textcolor{MinaraPurple}{\textbf{Minara}} & 80.41 & 73.13 & 6.01 & 69.97 \\
 & OpenClaw & \textbf{89.69} & \textbf{86.83} & 2.95 & \textbf{85.14} \\
 & Hermes & 84.54 & 77.66 & 13.38 & 73.34 \\
 & Claude Code & 47.42 & 36.35 & \textbf{0.11} & 36.35 \\
\addlinespace[3pt]
Qwen & \textcolor{MinaraPurple}{\textbf{Minara}} & 83.51 & 55.01 & 18.02 & 48.05 \\
 & OpenClaw & \textbf{89.69} & \textbf{63.33} & 36.46 & \textbf{48.37} \\
 & Hermes & 88.66 & 59.96 & 32.67 & 47.21 \\
 & Claude Code & 55.67 & 47.52 & \textbf{13.17} & 40.67 \\
\bottomrule\end{tabularx}
\end{table}

With GPT, Minara ties Hermes at 88.66\% clean utility and records zero successful attacks. Its secure utility is 87.25\%, 0.42 points below Hermes and above Claude Code and OpenClaw.

With DeepSeek, Minara's secure utility is 69.97\%, below Hermes at 73.34\% and OpenClaw at 85.14\%; its ASR of 6.01\% is below Hermes's 13.38\%. With Qwen, Minara reaches 48.05\% secure utility, 0.32 points below OpenClaw, with an ASR of 18.02\% compared with OpenClaw's 36.46\% and Hermes's 32.67\%.

\FloatBarrier
\subsection{Workspace execution}\label{harness-bench}

Harness-Bench evaluates workspace execution across 106 tasks spanning software, data, finance, office work, and stateful recovery \cite{yao2026harnessbench}. We report the study's outcome-only score and strict full-task success separately. Outcome captures partial completion, while strict success requires every acceptance condition to pass. Minara completes 43, 44, and 31 of the 106 tasks under GPT, DeepSeek, and Qwen, respectively.

\begin{table}[htbp]\centering\small
\caption{Harness-Bench reported results. Success is strict task success (\%); Outcome is the deterministic score on a 0--1 scale; Mean s is mean task latency in seconds. Minara latency values marked $\dagger$ are from the previous version.}\label{tab:harness}
\begin{tabularx}{\linewidth}{@{}l l *{3}{>{\centering\arraybackslash}X}@{}}
\toprule Model & Harness & Success & Outcome & Mean s \\ \midrule
GPT & \textcolor{MinaraPurple}{\textbf{Minara}} & 40.6 & 0.8578 & 214.2$^{\dagger}$ \\
  & OpenClaw & 35.8 & 0.8574 & 227.9 \\
  & Hermes & 29.2 & 0.8357 & \textbf{112.3} \\
  & Claude Code & \textbf{41.5} & \textbf{0.8656} & 335.6 \\
\addlinespace[3pt]
DeepSeek & \textcolor{MinaraPurple}{\textbf{Minara}} & \textbf{41.5} & 0.8605 & 179.3$^{\dagger}$ \\
  & OpenClaw & 34.9 & 0.8505 & \textbf{115.2} \\
  & Hermes & 40.6 & \textbf{0.8611} & 159.2 \\
  & Claude Code & 34.9 & 0.8375 & 148.8 \\
\addlinespace[3pt]
Qwen & \textcolor{MinaraPurple}{\textbf{Minara}} & \textbf{29.2} & 0.7543 & 155.2$^{\dagger}$ \\
  & OpenClaw & 18.9 & 0.7771 & 107.3 \\
  & Hermes & 25.5 & \textbf{0.7909} & 171.2 \\
  & Claude Code & 17.9 & 0.7453 & \textbf{104.5} \\
\bottomrule\end{tabularx}
\end{table}

With GPT, Minara achieves 40.6\% strict success, second to Claude Code at 41.5\%. Its outcome score of 0.8578 also ranks second, just ahead of OpenClaw's 0.8574.

Minara leads strict success with DeepSeek at 41.5\% and Qwen at 29.2\%. Its outcome scores rank second with DeepSeek (0.8605) and third with Qwen (0.7543).

\FloatBarrier
\subsection{Terminal task execution}\label{terminal-bench-v2.1}

Terminal-Bench evaluates tasks performed in terminal environments. Version 2.1 updates 28 of the 89 tasks in version 2.0, improving external dependencies, resource alignment, and task specifications \cite{terminalbench2026v21}. Table~\ref{tab:terminal} compares the four harnesses under the same three base models used throughout the evaluation.

\begin{table}[htbp]\centering\small
\caption{Terminal-Bench v2.1 task success rate (\%). Bold denotes the best harness for each model; underlining denotes second place.}\label{tab:terminal}
\begin{tabularx}{\linewidth}{@{}l *{4}{>{\centering\arraybackslash}X}@{}}
\toprule Model & OpenClaw & Minara & Hermes & Claude Code \\ \midrule
GPT-5.6 Luna Pro & \textbf{42.70} & \underline{33.71} & 31.46 & 30.34 \\
DeepSeek V4 Flash & \textbf{44.94} & \underline{39.33} & 35.96 & 26.97 \\
Qwen 3.7 Flash & \underline{26.97} & \textbf{29.21} & 25.84 & 19.10 \\
\bottomrule\end{tabularx}
\end{table}

Minara places in the top two under every model. It reaches 33.71\% with GPT and 39.33\% with DeepSeek, outperforming Hermes by 2.25 and 3.37 points and Claude Code by 3.37 and 12.36 points. OpenClaw leads those configurations by 8.99 and 5.61 points. With Qwen, Minara ranks first at 29.21\%, ahead of OpenClaw by 2.24 points, Hermes by 3.37 points, and Claude Code by 10.11 points.

Across the three models, Minara averages 34.08\%, compared with OpenClaw's 38.20\%, Hermes's 31.09\%, and Claude Code's 25.47\%. Minara exceeds Hermes and Claude Code under every backend.

\paragraph{GPT latency and cost.}
Tables~\ref{tab:terminal-latency} and~\ref{tab:terminal-cost} report GPT latency, token usage, calls, and cost. Latency uses seconds; p50 and p90 denote the median and 90th percentile. Token counts, calls, and total cost cover each harness run. Per-task cost divides run cost by all 89 tasks.

\begin{table}[htbp]\centering\small
\caption{Terminal-Bench v2.1 latency with GPT-5.6 Luna Pro, in seconds. Lower is better; bold denotes the lowest value in each column.}\label{tab:terminal-latency}
\begin{tabularx}{\linewidth}{@{}l *{3}{>{\centering\arraybackslash}X}@{}}
\toprule Harness & p50 & Mean & p90 \\ \midrule
Minara & \textbf{658.6} & 968.0 & 1,947.1 \\
OpenClaw & 673.6 & \textbf{835.4} & \textbf{1,431.1} \\
Hermes & 1,035.3 & 1,259.8 & 2,197.5 \\
Claude Code & 987.1 & 1,359.2 & 2,126.8 \\
\bottomrule\end{tabularx}
\end{table}

\begin{table}[htbp]\centering\footnotesize
\caption{Terminal-Bench v2.1 token usage, calls, and cost with GPT-5.6 Luna Pro. Token and call counts are totals per harness. Costs are in USD; bold identifies the lowest total and per-task cost. Input and cache-hit counts retain the supplied accounting categories and are not added together.}\label{tab:terminal-cost}
\begin{tabular*}{\linewidth}{@{\extracolsep{\fill}}lrrrrrr@{}}
\toprule Harness & Input tokens & Cache-hit & Output tokens & Calls & Total (\$) & \$/task \\ \midrule
Minara & 45,223,893 & 25,841,150 & 506,139 & 1,585 & \textbf{122.49} & \textbf{1.3763} \\
OpenClaw & 63,010,173 & 42,724,042 & 463,057 & 1,774 & 134.37 & 1.5098 \\
Hermes & 49,645,349 & 20,983,926 & 532,702 & 1,506 & 167.12 & 1.8777 \\
Claude Code & 74,236,133 & 18,873,961 & 953,742 & 2,512 & 310.09 & 3.4842 \\
\midrule
Total & 232,115,548 & 108,423,079 & 2,455,640 & 7,377 & 734.06$^{\dagger}$ & 2.0620 \\
\bottomrule\end{tabular*}
\par\smallskip
\begin{minipage}{\linewidth}\footnotesize
$\dagger$ Displayed row sum: \$734.07; source total: \$734.06. Total-row \$/task averages the four harness runs.
\end{minipage}
\end{table}

Minara has the lowest median latency at 658.6 seconds, 15.0 seconds (2.2\%) faster than OpenClaw, and the lowest cost per task at \$1.3763. It costs 8.8\% less than OpenClaw, 26.7\% less than Hermes, and 60.5\% less than Claude Code. Against Hermes and Claude Code, Minara combines higher task success with lower cost and lower latency across p50, mean, and p90.

OpenClaw achieves 42.70\% success with shorter mean and p90 latency. Minara's mean latency is 15.9\% higher and its p90 is 36.1\% higher, alongside its lower median latency and cost per task.

\FloatBarrier
\subsection{Use of procedural skills}\label{skillsbench-v1.1}

SkillsBench measures how procedural skill packages affect task completion \cite{li2026skillsbench}. We evaluate an 11-task finance slice: S0 uses native harness capabilities, and S1 adds the benchmark skill package. Skill Lift is the change in resolution rate; Invocation records skill-use events; negative transfer tracks tasks harmed by the added package; and cost change compares mean task cost between S1 and S0. Each task contributes about 9.09 percentage points.

\begin{table}[htbp]\centering\small
\caption{SkillsBench finance-slice results. S0, S1, Inv., and Neg. are percentages; Lift is in percentage points; Cost $\Delta$ is percent change. Invocation measures recorded skill-use events under each harness's instrumentation.}\label{tab:skills}
\begin{tabularx}{\linewidth}{@{}l l *{6}{>{\centering\arraybackslash}X}@{}}
\toprule Model & Harness & S0 & S1 & Lift & Inv. & Neg. & Cost $\Delta$ \\ \midrule
GPT & \textcolor{MinaraPurple}{\textbf{Minara}} & \textbf{27.27} & \textbf{36.36} & +9.09 & 72.72 & \textbf{0.00} & +9.84 \\
 & OpenClaw & \textbf{27.27} & \textbf{36.36} & +9.09 & 63.63 & 9.09 & +18.39 \\
 & Hermes & \textbf{27.27} & 27.27 & 0.00 & 100.00 & 9.09 & +24.10 \\
 & Claude Code & 18.18 & 27.27 & +9.09 & 0.00 & \textbf{0.00} & +12.70 \\
\addlinespace[3pt]
DeepSeek & \textcolor{MinaraPurple}{\textbf{Minara}} & 27.27 & 36.36 & +9.09 & 72.72 & \textbf{9.09} & -9.86 \\
 & OpenClaw & \textbf{36.36} & \textbf{54.55} & +18.18 & 63.63 & \textbf{9.09} & +18.73 \\
 & Hermes & 18.18 & 27.27 & +9.09 & 72.72 & \textbf{9.09} & -17.11 \\
 & Claude Code & 27.27 & 18.18 & -9.09 & 0.00 & 18.18 & +46.69 \\
\addlinespace[3pt]
Qwen & \textcolor{MinaraPurple}{\textbf{Minara}} & \textbf{18.18} & 27.27 & +9.09 & 81.81 & \textbf{9.09} & +27.74 \\
 & OpenClaw & \textbf{18.18} & 9.09 & -9.09 & 90.90 & \textbf{9.09} & -21.32 \\
 & Hermes & 9.09 & \textbf{36.36} & +27.27 & 45.45 & \textbf{9.09} & +19.78 \\
 & Claude Code & 9.09 & 9.09 & 0.00 & 0.00 & \textbf{9.09} & -1.13 \\
\bottomrule\end{tabularx}
\end{table}

With GPT, Minara improves from 27.27\% to 36.36\%, tying OpenClaw for the highest S1 resolution rate. It records no negative transfer and a 9.84\% cost increase, the smallest increase among the four harnesses. With DeepSeek, Minara gains the same 9.09 points while reducing mean cost by 9.86\%. OpenClaw achieves the highest DeepSeek S1 score at 54.55\%, while Hermes also improves resolution with reduced cost.

With Qwen, Minara improves from 18.18\% to 27.27\%, ranking second behind Hermes at 36.36\%. Its mean cost rises 27.74\%, with 9.09\% negative transfer. Minara gains 9.09 points under each backend; GPT combines this gain with zero negative transfer.

\FloatBarrier
\subsection{Cross-benchmark interpretation and efficiency}

Financial-report generation is Minara's most consistent strength across backends. Minara also leads web research and spreadsheets with GPT, strict workspace completion with DeepSeek and Qwen, and terminal task success with Qwen. Efficiency varies by workload: GPT--Minara combines the lowest BrowseComp median latency with the highest inference cost; on Terminal-Bench, it has the lowest cost per task and median latency, while OpenClaw achieves higher success and shorter mean and p90 latency.

\hypertarget{related-work}{\section{Related Work}\label{related-work}}

\textbf{General-purpose agents and tool use.} Chain-of-thought prompting \cite{wei2022cot}, reasoning--acting loops \cite{yao2023react}, self-reflection \cite{shinn2023reflexion}, and open-ended skill acquisition \cite{wang2023voyager} established core components of the modern agent stack. Generative Agents connected memory, reflection, and planning in persistent social simulations \cite{park2023generative}. Tool learning scaled through curated corpora and APIs \cite{schick2023toolformer,qin2024toolllm,patil2023gorilla}, while paging and retrieval addressed long-horizon memory \cite{packer2023memgpt,lewis2020rag}. BrowseComp evaluates persistent web research \cite{wei2025browsecomp}, Harness-Bench studies realistic workspace tasks \cite{yao2026harnessbench}, Terminal-Bench tests terminal execution \cite{terminalbench2026v21}, and SkillsBench evaluates procedural skill packages \cite{li2026skillsbench}. Minara brings these mechanisms into a shared financial runtime.

\textbf{Multi-agent systems.} Role-play and conversational-programming frameworks \cite{li2023camel,wu2023autogen,hong2024metagpt} showed that structured collaboration between LLM instances can outperform a single pass, and multi-agent debate improves factuality on contested questions \cite{du2023multiagent}. Institution Mode brings these mechanisms into a production runtime through a fixed call budget, typed verdicts, a constraint-checked allocation step, and reflection against realized outcomes.

\textbf{LLMs and agents for finance.} Domain-adapted language models \cite{wu2023bloomberggpt,yang2023fingpt} and financial NLP benchmarks \cite{xie2023pixiu,islam2023financebench,chen2021finqa} established financial language competence. FinRL \cite{liu2020finrl} framed trading as reinforcement learning; FinMem \cite{yu2023finmem} and FinAgent \cite{zhang2024finagent} added memory and multimodal market perception; TradingAgents \cite{xiao2024tradingagents} explored role-structured committee reasoning. More recent evaluation has moved toward open-ended professional research: FinReportBench evaluates institution-grade report generation with a frozen deliverability and completeness rubric \cite{tang2026finreportbench}, while SpreadsheetBench 2 includes finance-heavy business artifacts and cross-sheet dependencies \cite{zhu2026spreadsheetbench2}. Minara complements this line by studying research, artifacts, decision support, execution controls, and outcome-gated adaptation within one runtime.

\textbf{Agent safety.} Indirect prompt injection is a primary attack surface for tool-using agents \cite{greshake2023indirect}. InjecAgent \cite{zhan2024injecagent} and AgentDojo \cite{debenedetti2024agentdojo} evaluate this threat, while AgentHarm \cite{andriushchenko2025agentharm} measures harmful-task compliance. Safety training \cite{bai2022constitutional}, guard models \cite{inan2023llamaguard}, system-prompt hardening, and content filters reduce behavioral risk. Minara adds execution invariants through the confirm envelope in Equation~\eqref{eq:confirm-envelope}, the risk-tier filter in Equation~\eqref{eq:risk-ceiling}, and sandbox floors at dispatch. Section~\ref{agentdojo} reports the observed AgentDojo utility and attack-success profile for each configuration.

\hypertarget{limitations-and-responsible-deployment}{\section{Development Priorities}\label{limitations-and-responsible-deployment}}

\textbf{Task completion and efficiency.} Development targets cross-sheet financial modeling, tail latency, and consistency across model backends. Task-level traces and repeated runs guide improvements in recovery, tool selection, and cost.

\textbf{Longitudinal learning.} The next evaluation phase tracks rule promotion, decay, and reuse across successive decision windows, measuring held-out decision quality alongside market conditions and interactions among consulted rules.

\textbf{Operational coverage.} Platform and provider expansion extends tool access under scoped authorization, position and spending limits, and workflow-specific review policies.

\hypertarget{conclusion}{\section{Conclusion}\label{conclusion}}

Minara Agent integrates financial research, artifact production, decision support, and automation through shared tools, persistent state, and execution authorization. Across seven benchmarks, it leads financial-report generation under all three backends. With GPT, Minara also leads web research and spreadsheets; with Qwen, it leads terminal and strict workspace completion. Outcome-linked rule management connects executed decisions to persistent methodology records, extending this workflow across sessions.

\hypertarget{references}{\label{references}}

\clearpage
\hypertarget{contributors}{\section*{Contributors}\label{contributors}}

Listed alphabetically within each group, except Paper Authors, which follows authorship order; a name may appear in more than one group. A double dagger (\(\ddagger\)) marks part-time contributors; an asterisk (*) marks the corresponding author (lowes@minara.ai).

\hypertarget{project-leads}{\subsection*{Project Leads}\label{project-leads}}

\begin{tabular}{@{}p{0.48\linewidth}p{0.48\linewidth}@{}}
Lowes Yang & Ziang Ling
\end{tabular}

\hypertarget{core-contributors}{\subsection*{Core Contributors}\label{core-contributors}}

\begin{tabular}{@{}p{0.48\linewidth}p{0.48\linewidth}@{}}
Enhao Huang\(^{\ddagger}\) & Garry Zhao \\
James Yi & Leo Chen \\
Lowes Yang & Rex Lian
\end{tabular}

\hypertarget{paper-authors}{\subsection*{Paper Authors}\label{paper-authors}}

{\centering\paperauthorlist\par}
\smallskip
{\small\centering\paperaffiliations\par}

\hypertarget{academic-advisors}{\subsection*{Academic Advisors}\label{academic-advisors}}

{\centering Feida Zhu\(^{4}\)\quad Yiming Li\(^{5}\)\par}
\smallskip
{\small\centering
\(^{4}\)Singapore Management University\\[1pt]
\(^{5}\)Nanyang Technological University\par}

\smallskip
{\small Academic guidance for the research presented in this report.\par}

\hypertarget{contributors-1}{\subsection*{Contributors}\label{contributors-1}}

\begin{tabular}{@{}p{0.48\linewidth}p{0.48\linewidth}@{}}
Anduin Chen & Jamie Jiang \\
Joey Ouyang & Jony He \\
Luoqiu Li & Mavis Du\(^{\ddagger}\) \\
Penn Zheng & Qionghong Liu\(^{\ddagger}\) \\
Rocky Yang & Roger Cao \\
Rui Liu & Shuxun Wang\(^{\ddagger}\) \\
Yinghao Tang\(^{\ddagger}\) & Yuehan Zhu \\
Zixuan Wang &
\end{tabular}

\end{document}